\documentclass[aps,prd,preprint,nofootinbib,superscriptaddress]{revtex4-2}
\usepackage{epsf,epsfig,graphics,graphicx}
\usepackage{verbatim,color,ulem}
\newcommand{\be}{\begin{equation}}
\newcommand{\ee}{\end{equation}}
\newcommand{\bea}{\begin{eqnarray}}
\newcommand{\eea}{\end{eqnarray}}
\newcommand{\ba}{\begin{array}}
\newcommand{\ea}{\end{array}}
\usepackage{amssymb,amsmath,amsthm,graphicx}
\usepackage[mathscr]{eucal}
\usepackage{enumerate,color,verbatim,multirow,comment}

\begin{document}

\title{Decoherence from the  Sachdev-Ye-Kitaev  model}
\author{Da-Shin Lee}
\email{dslee@gms.ndhu.edu.tw}
\affiliation{Department of Physics, National Dong Hwa University, Hualien 974301, Taiwan, R.O.C.}
\author{Chen-Pin Yeh}
\email{chenpinyeh@gms.ndhu.edu.tw}
\affiliation{Department of Physics, National Dong Hwa University, Hualien 974301, Taiwan, R.O.C.}
\affiliation{Physics Division, National Center for Theoretical Sciences, Taipei 106319, Taiwan, R.O.C.}

\begin{abstract}
In this note, we study the decoherence of a particle probe in a Sachdev-Ye-Kitaev (SYK) environment. The SYK is a fermionic system in 0+1 dimensions with all-to-all random coupling. We derive the influence functional in the linear response region by integrating out the N copies of fermionic degrees of freedom. Next, we study the decoherence of the particle due to quantum and thermal fluctuations of the environment. Using the large N holography, we can compare our results with decoherence due to the presence of black holes. Using SYK model techniques, we calculate the low-energy and large-$q$ corrections to the decoherence rate, where $q$ is the number of fermions in the coupling vertex.
\end{abstract}

\maketitle

\section{introduction}
In semiclassical gravity theory, black holes exhibit thermal behavior. A nearby quantum system may lose coherence due to long-range interaction with black holes. As shown in \cite{DSW_22,DSW_23}, the long-wavelength modes of black holes cause a constant decoherence rate at late times. This is consistent with the idea that black holes are normal quantum systems in thermal equilibrium.  However, this consistency has only been tested in the perturbative region. It would be interesting to see if this consistency persists in non-perturbative regions since the thermal behavior of black holes is closely related to the information loss problem, and we expect that non-perturbative effects could change this picture. One way to study non-perturbative effects is through holographic duality. In \cite{Lee_25}, we employed the influence functional formalism in AdS/CFT to study the decoherence of a particle probe in a boundary theory dual to a black hole geometry. Although our setup makes stringy corrections easy to calculate, we still rely on classical bulk geometries or the large $N$ limit from the boundary's perspective. Therefore, despite including large ('t Hooft) coupling effects, our findings are still semi-classical in nature. To probe decoherence beyond the semiclassical approximation of black holes, we look for a holographic duality with a more tractable boundary theory in the current work. The Sachdev-Ye-Kitaev (SYK) model (see \cite{Juan_16,Joe_16} for reviews) is one such example. It captures many interesting behaviors of black holes, such as the fastest scrambling and maximal chaos, and the quantum corrections are easier to calculate.

The dissipative behaviors of SYK-like models were also studied in \cite{Ryu_26} (see also the references therein), where they coupled the SYK fields to the scalars with random couplings. The scalars mediate the coherence loss to the environment, which causes the SKY fields to enhance or suppress the scrambling depending on the number of fermions in the interaction vertex (we call $q$ in the current work). In our setting, however, the SYK fields play the role of the environment (as a model of black holes), and the scalar, as a particle probe, doesn't backreact to the SYK fields. The particle probe is initially prepared in a quantum superposition state, and the interference experiment is conducted following interaction with the SYK environment. Furthermore, the decoherence observed in the interference patterns demonstrates the extent to which the SYK environment retrieves information from the particle. We found that the decoherence behavior depends on $q$. In the regions when the approximation for the low energy expansion is valid, the decoherence effect is enhanced as $q$ increases. This is consistent with the results in \cite{Ryu_26}, where the scrambling effect is also enhanced as $q$ increases. Diffusion and decoherence in SYK-like models have also been examined in \cite{Yingfei_16} and \cite{Javier_16}. Rather than treating SYK fields as a noisy environment, these studies coupled multiple copies of the SYK model and considered the information flow between them.

To further clarify the physics underlying our result, we will also compare it with those in other open quantum systems. Within these systems, the spectral density function measures how strongly the system connects to the environment's different frequency modes. The spectrum's power-law behavior at low frequencies, $\propto \omega^{s}$, is classified as subohmic, ohmic, or supraohmic for $0<s<1$, $s=1$, and $s>1$, respectively.
In a subohmic environment, low frequency modes dominate and induce overdamped dynamics, which rapidly destroy quantum coherence because these modes completely scramble the system's phase relations. In an ohmic environment, the system's dynamics experience friction proportional to velocity. Compared to a subohmic environment, coherence persists over longer periods. In contrast, the system interacts with the supraohmic environment via high frequency modes, and the system exhibits underdamped oscillations.
In our case, the spectral density function is derived from the low energy expansion of the Hadamard function in frequency space, $G_H(\omega)\propto \omega^{4/q-1}$, where $q$ represents the number of fermions in the vertex. Consequently, the SYK models can realize the above-mentioned three behaviors of the spectral density function. Furthermore, when $q>4$, a negative scaling parameter in the spectral density (that is $s<0$) is possible, which is referred to as the deep subohmic environment, allowing long-wavelength (IR) modes to strongly dominate the fluctuations. Although $q$ in our case is restricted to positive integers, the spectral density function for scale invariant field theories can be adjusted to any value by tuning the conformal dimension of the operators to which the system couples\cite{Arguelles}. Furthermore, in more realistic condensed matter systems of fermions (see \cite{Withoff} for example), the spectral density function can also be engineered to achieve any scaling value.

In the following sections, we first review the SYK model and then set up the influence functional formalism for a particle probe coupled to SYK environments. Finally, we will study the decoherence effects due to the SYK environments in the large $N$ and low energy limits with various corrections.

\section{SYK environments}
The SYK model we consider has the following Hamiltonian:
 \be
 \label{SYK}
 \hat H_{SYK}=(i)^{\frac{q}{2}}\sum_{1\leq i_1\le i_2\le...\le i_q\leq N} J_{i_1i_2...i_q}\hat \psi_{i_1}\hat \psi_{i_2}...\hat \psi_{i_q}\, ,
 \ee
 where $\hat \psi_i$'s are Hermitian fermionic operators (Majorana fields) that satisfy $\{\hat \psi_i,\hat \psi_j\}\equiv \hat \psi_i \hat \psi_j+\hat \psi_j \hat \psi_i=\delta_{ij}$ and $\hat \psi_i^{\dagger}=\hat \psi_i$ for $i,j=1,...,N$. $J_{i_1i_2...i_q}$'s are independent random couplings of a Gaussian distribution with the zero mean and the variant $\sigma^2=\frac{J^2(q-1)!}{N^{q-1}}$. Thus, in this $0+1$-dimensional model, the only dimensionful parameter is $J$, which has units of energy. In the current work, we take a limit of the large number of fermion species, $N$. Although the number of fermions in the interaction, $q$, is physically sensible only as a positive integer, it is treated as a free parameter.

In the low energy limit, the large $N$ SYK model reaches a conformal fixed point. This fixed point possesses a holographic dual to the $1+1$-dimensional JT gravity theory (see \cite{Gabor_17} for a helpful review). Evidence supporting this duality includes the shared emergence of an SL(2,R) reparameterization symmetry within low energy regions. The JT gravity has an $AdS_2$ black hole vacuum and thus can be a playground for black hole physics. For example, many interesting semiclassical behaviors of black holes can be reproduced from the boundary SYK model, such as the thermodynamic properties and maximal chaos. Even though the analytical finite $N$ calculation is still out of reach, it is possible to make many interesting corrections to this semiclassical picture, such as the large $q$ expansion and the large $q/N$ expansion in the limits that $q\rightarrow\infty$ and $N\rightarrow\infty$\cite{Antonio_17}. Armed with these tools, we plan to probe the black hole decoherence behavior through the SYK model. In the next section, we will describe our setup.

\section{{Influence functionals}}
  For the formalism of influence functional in fermionic environments, we follow closely the work \cite{Chen_87}. We consider a particle probe of mass $m$ coupled linearly to the SYK degrees of freedom with the following Hamiltonian:
   \be
   \label{Hamiltonian}
   \hat H=\frac{\hat p^2}{2m}+V(\hat z)+\frac{1}{2} g\hat z \sum_{ij}A_{ij}\hat \psi_i\hat \psi_j+\hat H_{SYK}\, , 
     \ee
where $\hat H_{SYK}$ is as in (\ref{SYK}). As the particle acts as a probe, its response to the environment is not greatly affected by how it couples to the SYK fields.  We characterize the linear coupling constant by $g$, and, without lost of generosity we can take the matrix $A_{ij}$ to be anti-symmetric and normalized such that $Tr A^2=-N$. The external potential $V(z)$ is applied as in \cite{Lee_25} to dictate the prescribed particle's trajectories in the decoherence studies.

\begin{figure}\label{fig1}
\centering
\includegraphics[width=\columnwidth]{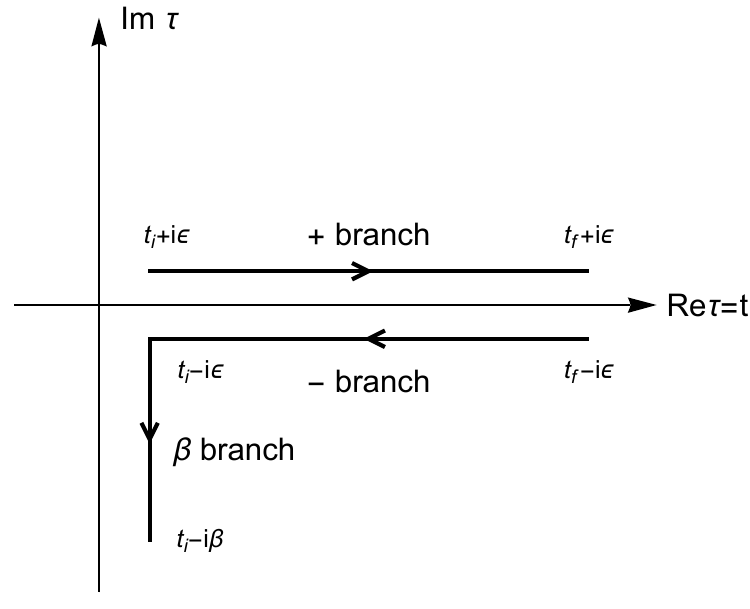}
\caption{The contour $C$ (Baym-Kadanoff contour). The particle degree of freedom, $z(\tau)$ lives on the $+$ branch and $-$ branch only. The fermions $\psi_i(\tau)$ live on the $+$ branch, $-$ branch and $\beta$ branch. The path-order described in the text is with respect to the direction of this contour $C$. In the end of the calculation, we take the $\epsilon\rightarrow 0$ limit.}\label{contour}
\end{figure}

Let us consider the initial state, which is described by the density operator as
\be
\hat \rho(t_i)=e^{-\beta\hat H_{SYK}}\otimes\hat \rho_z(t_i)\, ,
\ee
where $\beta$ is the inverse temperature of the SYK environment and in the zero temperature case,  $\beta\rightarrow\infty$. And $\hat \rho_z(t_i)$ is the initial density operator for the particle probe. We are interested in the effective dynamics of the particle probe following the time evolution from $t_i$ to $t_f$ under the Hamiltonian in (\ref{Hamiltonian}). This effective particle dynamics is captured by the reduced density matrix, which is defined by tracing out the SYK degrees of freedom.
In the position space of the particle probe, with $\hat z|x\rangle=x|x\rangle$, the reduced density matrix can be written as,
 \be
 \label{evolveelectron} 
  \rho_r(x,y,t_f)\equiv Tr_{SYK}\left[\langle x|e^{-i\hat H (t_f-t_i)}\hat \rho(t_i)e^{i\hat H (t_f-t_i)}|y\rangle \right]\equiv \int dx'dy' \mathcal{J}(x,y,t;x',y',t_i)\rho_z(x',y',t_i)\,, 
   \ee
where the propagating function, 
\be
\mathcal{J}(x,y,t_f;x',y',t_i)=Tr_{SYK}\left[e^{-\beta\hat H_{SYK}}\langle y'|e^{i\hat H (t_f-t_i}|y\rangle\langle x|e^{-i\hat H (t_f-t_i)}|x'\rangle\right] 
\ee
can be expressed by the path integral as
  \bea
  &&\mathcal{J}(x,y,t_f;x',y',t_i)=\int \mathcal{D}[z]\prod_{i}\mathcal{D}[\psi_i]\exp\bigg\{i\int_C d\tau (\frac12m\dot z^2-V(z)
  \nonumber\\ 
  && +\frac{i}{2}\sum_i\psi_i \dot\psi_i-i^{\frac{q}{2}}\sum_{1\leq i_1\le i_2\le...\le i_q\leq N} J_{i_1i_2...i_q}\psi_{i_1} \psi_{i_2}...\psi_{i_q}-gz\sum_i\psi_i\psi_i) \bigg\} \,,  
  \label{propagator} 
    \eea
where $\dot z(\tau)\equiv\frac{d}{d\tau}z(\tau)$ and $\dot \psi_i(\tau)=\frac{d}{d\tau}\psi_i(\tau)$. The integration over $\tau$ is along the contour $C$, which is shown in Fig.~\ref{contour} . There are three branches on $C$, consisted of the segment $[t_i+i\epsilon,t_f+i\epsilon]$, $[t_f-i\epsilon,t_i-i\epsilon]$ and $[t_i-\epsilon,t_i-i\beta]$, which we denote as $+$ branch, $-$ branch and $\beta$ branch respectively. The boundary conditions are given by $z(t_i+i\epsilon)=x'$, $z(t_f+i\epsilon)=x$, $z(t_f-i\epsilon)=y$, $z(t_i-i\epsilon)=y'$,and $\psi_i(t_i+i\epsilon)=-\psi_i(t_i-i\beta)$. The fermions fields defined on all three branches while the particle, $z(\tau)$ lives on $+$ branch and $-$ branch only. The path integral can be defined by expanding the particle's variable $z$ and the field $\psi$ as $z(\tau)=\sum_a f^a(\tau) c_a$ and $\psi_i(\tau)=\sum_{aj} g_i^{aj}(\tau)\eta_{aj}$ over some complete c-number functions $f^a(\tau)$'s and $g_i^{aj}(\tau)$'s that satisfy the above boundary conditions. While the expansion coefficients $c_a$'s are c-numbers, $\eta_{aj}$'s are Grassmann numbers that satisfy $\{\eta_{ai},\eta_{bj}\}=0$.

Following \cite{Yeh_15}, we can define the influence functional by integrating out the fermionic degree of freedom first, and divide the path integral of the particle $z(\tau)$ into two parts, the function along $+$ branch is denoted as $z^+(\tau)$ and $-$ branch $z^-(\tau)$. We then have
\be
    \mathcal{J}({z}_f,\tilde{{z}}_f,t_f;{z}_1,{z}_2,t_i)=\int\!\!\mathcal{D}[{z}^+]\!\!\int\!\!\mathcal{D}[{z}^-]\;\exp\left[i\int_{t_i}^{t_f}dt\left(L_{z}[{z}^+]-L_{z}[{z}^-]\right)\right]\mathcal{F}[{z}^+,{z}^-]\,,
\ee
where $L[z]=\frac12 m \dot z^2-V(z)$ is the particle Lagrange. We then do the average over the random couplings $J_{i_1i_2...i_q}$ at this stage on the influence functional as
  \bea
 && \langle \mathcal{F}[z^+, z^-] \rangle\equiv\int \prod_{1\leq i_1\le i_2\le...\le i_q\leq N}dJ_{i_1i_2...i_q}\exp\bigg\{-\sum_{1\leq i_1\le i_2\le...\le i_q\leq N}\frac{J_{i_1i_2...i_q}^2}{2 \sigma^2}\bigg\} \mathcal{F}[z^+, z^-]\nonumber \\
 &&=\int \prod_{i}\mathcal{D}[\psi_i]\exp\bigg\{i\int_C d\tau (\frac{i}{2}\sum_i\psi_i \dot\psi_i-\frac12gz\sum_{ij}A_{ij}\psi_i\psi_i)
  \nonumber\\
  &&\quad\quad\quad\quad\quad\quad\quad\quad -(i)^{\frac{q}{2}}\frac{(q-1)!J^2}{N^{q-1}}\int_C\int_C d\tau_1d\tau_2\frac{1}{q!}(\sum_i\psi_{i}(\tau_1) \psi_{i}(\tau_2))^q\bigg\} \, .
  \eea

 To make the path integration over the field $\psi_i(\tau)$ easier and incorporate the large $N$ limit, the standard approach is to introduce the auxiliary fields $G(\tau_1,\tau_2)$ and $\Sigma(\tau_1,\tau_2)$, with the following identity:
  \be
  1=\int \mathcal{D}[G]\mathcal{D}[\Sigma]\exp\bigg\{-i\frac{N}{2}\int_C\int_C d\tau_1d\tau_2\Sigma(\tau_1,\tau_2)\left(G(\tau_1,\tau_2)-\frac1{N}\sum_i\psi_i(\tau_1)\psi_i(\tau_2)\right)\bigg\}\, .
   \ee
Note that the integration over $\Sigma$ gives
\be
\label{Gf}
G(\tau_1,\tau_2)=\frac1N\sum_i\psi_i(\tau_1)\psi_i(\tau_2)\, .
\ee
We can then integrate out $\psi_i$ to obtain
\bea
 &&\langle  \mathcal{F}[z^+, z^-] \rangle\equiv \int \mathcal{D}[G]\mathcal{D}[\Sigma] \exp \left\{-\frac12S_{IF}[G,\Sigma,z^+, z^-]\right\}\nonumber\\
 &&=\int \mathcal{D}[G]\mathcal{D}[\Sigma] \sqrt{\det\left(I(i\partial_{\tau}-\Sigma)-gzA\right)} \exp\bigg\{-i\frac{N}{2}\int_C\int_C d\tau_1d\tau_2 (\Sigma G-\frac{J^2}{q}G^q)\bigg\} \,.\nonumber\\
 \eea
 Here we define the effective action to be
 \be
 S_{IF}[G,\Sigma,z^+, z^-]=\frac12 Tr\ln\frac{1}{I(i\partial_{\tau}-\Sigma)-gzA} -i \frac{N}{2}\int_C\int_C d\tau_1d\tau_2 (\Sigma G-\frac{J^2}{q}G^q )\, ,
 \ee
 where $I$ is a $N\times N$ identity matrix and $A$ is the anti-symmetric matrix with the component $A_{ij}$. In the linear response region (or the so-called dipole approximation), we consider the terms $gz(\tau)A_{ij}$ to be small compared to other terms in the action. Here we first define the operators:
 \be
 \hat O_0\equiv I(i\partial_{\tau}-\Sigma),~~~\hat O_g\equiv gz(\tau)A,~~~\hat G_0\equiv \hat O_0^{-1}\, .
 \ee
 The trace term can then be expanded perturbatively as follows:
 \be
Tr\ln\frac{1}{I(i\partial_{\tau}-\Sigma )-gzA}=Tr\ln\frac{1}{\hat O_0+\hat O_g}\simeq  N Tr\ln\frac{1}{i\partial_{\tau}-\Sigma} + Tr\left(\hat G_0\hat O_g+\frac12\hat G_0\hat O_g\hat G_0\hat O_g+...\right)\, .
 \ee
 We can write the  term linear in $g$ in the trace as,
  \be
  Tr (\hat G_0\hat O_g )=\int_C G(\tau,\tau)gz(\tau)d\tau Tr(A)\, .
   \ee
Since A is anti-symmetric, this  term  vanishes. The term of $g^2$ in the trace can be written as
  \be
  \label{g2}
  \frac12 Tr(\hat G_0\hat O_g\hat G_0\hat O_g)=\frac12 \int_C\int_C d\tau_1 d\tau_2 G(\tau_1,\tau_2)G(\tau_2,\tau_1)gz(\tau_1)gz(\tau_2) Tr(A^2)\, .
  \ee
 Since $Tr(A^2)=-N$, this term  is proportional to $N$.
 Thus, to the order of $g^2$, the effective action from the influence functional is obtained as
 \begin{eqnarray}
 S_{IF}[G,\Sigma,z^+, z^-]&& \simeq \frac{N}{2}  Tr\ln\frac{1}{i\partial_{\tau}-\Sigma} -i \frac{N}{2}\int_C\int_C d\tau_1d\tau_2 \left(\Sigma G-\frac{J^2}{q}G^q \right) \nonumber\\
 && +\frac{N}{2} \int_C\int_C d\tau_1 d\tau_2 G(\tau_1,\tau_2)G(\tau_2,\tau_1)gz(\tau_1)gz(\tau_2) \, .
 \end{eqnarray}
In this way, we observe that, up to linear order in $g$, the SYK fields decouple from the particle.
And, in the large $N$ limit, the classical configurations, $G_c(\tau,\tau')$ and $\Sigma_c(\tau,\tau')$ dominate the path integration, and they satisfy
   \be
   \label{eom}
  (i\partial_{\tau}-\Sigma) G_c(\tau,\tau')=\delta(\tau-\tau'),~\mbox{and}~\Sigma_c(\tau,\tau')=J^2 G_c^{q-1}(\tau,\tau')\,.
   \ee
These are exactly the large $N$, Schwinger-Dyson equations for the SYK fields. The motion of the particle probe, $z(\tau)$ is considered  in this fixed SYK background. After integrating out the fields, $G$ and $\Sigma$, using this saddle in terms of the solutions of (\ref{eom}), we have the average influence functional  as
  \be
   \langle  \mathcal{F}[z^+, z^-] \rangle\simeq \exp \bigg\{\frac12 N \int_C\int_C d\tau_1 d\tau_2 G_c(\tau_1,\tau_2)G_c(\tau_2,\tau_1)gz(\tau)gz(\tau_2)\bigg\}\, .
   \ee
As noted earlier, since $z(\tau)$ vanishes in the $\beta$ branch of the contour $C$ (see Fig.~\ref{contour}),  integrating out the SYK fields gives the influence functional that can be divided into the degree of freedoms on $+$ branch and $-$ branch,
  \bea
  \label{IF}
  &&\langle \mathcal{F}[z^+,z^-] \rangle \simeq \exp\bigg\{\frac{i}{2}\int_{t_i}^t dt_1\int_{t_i}^{t} dt_2(z^+ (t_1)G^{++}(t_1,t_2)z^+ (t_2)-z^+(t_1)G^{+-}(t_1,t_2)z^-(t_2)\nonumber\\&&~~~-z^-(t_1)G^{++}(t_1,t_2)z^+(t_2)+z^-(t_1)G^{--}(t_1,t_2)z^-(t_2))\bigg\}\, ,
   \eea
 where
 \bea
 \label{GG}
 &&G^{++}(t_1,t_2)= \frac{ig^2N}{2}\mathcal{P}\{G_c(t_1+i\epsilon,t_2+i\epsilon)G_c(t_2+i\epsilon,t_1+i\epsilon)\}\nonumber\\
 &&G^{--}(t_1,t_2)= \frac{ig^2N}{2}\mathcal{P}\{G_c(t_1-i\epsilon,t_2-i\epsilon)G_c(t_2-i\epsilon,t_1-i\epsilon)\}\nonumber\\
 &&G^{+-}(t_1,t_2)=\frac{ig^2N}{2}\mathcal{P}\{G_c(t_1+i\epsilon,t_2-i\epsilon)G_c(t_2-i\epsilon,t_1+i\epsilon) \}\nonumber\\
  &&G^{-+}(t_1,t_2)= \frac{ig^2N}{2}\mathcal{P}\{G_c(t_1-i\epsilon,t_2+i\epsilon)G_c(t_2+i\epsilon,t_1-i\epsilon) \}
  \eea
  The $i\epsilon$-symbol indicates which path the Green's functions are evaluated on, and the path ordering over the path $C$ is indicated by the symbol $\mathcal{P}\{\}$ (see Fig.~\ref{contour}). From the influence functional, it is also possible to derive the Langevin equation that describes the semi-classical motion of the particle probe in \cite{Lee_19} as
 \be
 \label{Langevin}
 m\ddot{Z}(t)-V'(Z(t))+\int dt'G_R(t,t')Z(t')=\eta(t)\, ,
 \ee
where $Z(t)\equiv\frac12(z^+(t)+z^-(t))$, and $\eta(t)$ is the Gaussian random force with the correlator $\langle \eta(t)\eta(t')\rangle=G_H(t,t')$, given by the Hardamard function defined as
\be
\label{GH}
G_H(t,t')=\frac{i}4(G^{++}(t,t')+G^{--}(t,t')+G^{+-}(t,t')+G^{-+}(t,t'))\, .
\ee
And the retarded Green's function is obtained as
\be
\label{GR}
G_R(t,t')\equiv G^{++}(t,t')-G^{+-}(t,t')\, .
\ee
Thus we see that the particle dynamics is captured by the retarded Green's function, which characterizes the dissipation of the particle,  and the Hardamard function which characterizes the fluctuations and also related to the spectral density function of the environment. These analytical structures imply the fluctuation-dissipation relation (see \cite{Yeh_15} for example), which we will use later.

\section{Green's functions}

The decoherence and dissipation effects from the environment on the particle probe can be derived from the Langevin equation (\ref{Langevin}). We will therefore first derive the late time behaviors of the various Green's functions of the environmental SYK fields. It has been found that, in the low energy limit (or the late time limit, when $tJ\gg1$), the leading order solution to the equation (\ref{eom}), by ignoring the time derivative term,  is given by (see, for example, \cite{Gabor_17} for a review; note that, in most literature, the Green's functions are given in Euclidean time, which is related to real time\footnote{The relation between the Lorentzian Green's functions and the Euclidean Green's functions is not unique, since they are not analytic at $t'=t$. Eq. (\ref{Gc}) is obtained by the continuation from the $t_E-t'_E>0$ branch. The other continuation is related to this one by a time reversal transformation.} by $t_E=it$) as
\be
 \label{Gc}
 G_c=G^0_c(t,t')=\frac{b e^{-i\pi\Delta}}{(t-t')^{2\Delta}}\, ,
 \ee
where
\be
\Delta=\frac1q,~~~b^q=\frac1{2 \pi J^2}\left(\frac12-\frac1q\right)\csc\frac{2\pi}{q}\, .
\ee
And $\Sigma^0_c(t,t')$ is related to $G^0_c(t,t')$ by the second equality in (\ref{eom}). These field correlators take the form of a scale invariant theory, which suggests that they could have a gravitational dual in which the scale invariance is realized as an asymptotic isometry. The finite temperature low energy Green's function is also found by imposing the periodic boundary condition in the Euclidean time, $t_E$, direction,
\be
\label{GT}
G_c^{\beta}(t_E,t'_E)=b\left(\frac{\pi}{\beta\sin\frac{\pi}{\beta}(t_E-t'_E)}\right)^{2\Delta}\mbox{sgn}(t_E-t'_E)\, ,
\ee
where $\beta=\frac1T$ is the inverse temperature.

\subsection{zero temperature case}

From the low energy Green's functions for the SYK fields, we can obtain the influence functional (\ref{IF}) by using (\ref{GG}). For example, in the zero-temperature case, we have
\bea
&&G^{++}(t,t')= \frac{ig^2N}{2}\left(\frac{b^2e^{-2i\pi\Delta}}{(t-t')^{4\Delta}}\Theta(t-t')+\frac{b^2e^{-2i\pi\Delta}}{(t'-t)^{4\Delta}}\Theta(t'-t)\right)\, ,\nonumber\\
&&G^{+-}(t,t')=\frac{ig^2N}{2}\frac{b^2e^{-2i\pi\Delta }}{(t'-t)^{4\Delta}}\, ,\nonumber\\
&&G^{--}(t,t')= \frac{ig^2N}{2}\left(\frac{b^2e^{-2i\pi\Delta}}{(t'-t)^{4\Delta}}\Theta(t-t')+\frac{b^2e^{-2i\pi\Delta }}{(t-t')^{4\Delta}}\Theta(t'-t)\right)\, ,\nonumber\\
&&G^{-+}(t,t')=\frac{ig^2N}{2}\frac{b^2e^{-2i\pi\Delta}}{(t-t')^{4\Delta}}\, .
\eea
 Using (\ref{GR}), the retarded Green's function is obtained as
\be
G_R(t,t')=g^2N\sin(2\Delta\pi)\frac{b^2}{(t-t')^{4\Delta}}\Theta(t-t')\, .
\ee
In the frequency space, it becomes
 \bea \label{G_re}
 &&G_R(\omega)\equiv \int dt G_R(t,0)e^{i\omega t}\nonumber\\
 &&=g^2Nb^2\sin(2\Delta\pi)\Gamma(1-4\Delta)|\omega|^{4\Delta-1}\left(i\cos(2\Delta \pi)\mbox{sgn}(\omega)+\sin(2\Delta\pi)\right)\,.
 \eea
Note that this expression needs special care for $q=2$ and $q=4$, when $\Delta=\frac{1}{q}$ is an integer. As $q=4$, the retarded Green's function instead has the form,
\be
G_R(\omega)=g^2Nb^2(-\gamma_E-\ln|\omega|+\frac{i}{2}\pi \mbox{sgn}\omega)\,  \quad \rm{for}\, q=4\, ,
\ee
after removing the frequency-independent divergence from its real part. In the above formula, $\gamma_E$ is the Euler constant and $b=1/(8\pi J^2)^{1/4}$. The imaginary part of relevance to the Hadamard Green's function agrees with (\ref{GH0}) in the limit $q=4$. For $q=2$, the retarded Green's function from (\ref{G_re}) reduces to
\be 
G_R(\omega)=g^2Nb^2\bigg(\frac{i}{2}\pi \omega \bigg)\,  \quad \rm{for}\, q=2\, ,
\ee
with $b=1/2\pi J$. As can be seen in \cite{Juan_16}, the exact Euclidean Green function can be obtained as
\be 
G(\omega_E)=\frac{-2}{i\omega_E+i\mbox{sgn}\omega\sqrt{4J^2+\omega_E^2}}\, \quad \rm{for}\,  q=2\, .
\ee
Following the analytical continuation and the expansion for small $\omega$, the Fourier transform to real-time matches (\ref{Gc}) when $q=2$, thereby yielding the results (\ref{G_re}) in the IR limit. Later we will see that the physical observables, in particular, the decoherence functional defined in section \ref{decoherence}  changes continuously across $q=2$ and $q=4$ in the IR limit. To derive $G_H(t,t')$, we may employ either (\ref{GH}) or the fluctuation-dissipation theorem at zero-temperature, as shown below. In terms of the fluctuation-dissipation relation, the Hadamard function $G_H(t,t')$ in frequency space is given by
\be
\label{GH0}
G_H(\omega)=\mbox{sgn}(\omega)\mbox{Im}G_R(\omega)=\frac{g^2Nb^2}{2}\Gamma(1-4\Delta)\sin(4\Delta\pi)|\omega|^{4\Delta-1}=\frac{g^2Nb^2}{2}\frac{\pi}{\Gamma(4\Delta)}|\omega|^{4\Delta-1}\, .
\ee
Note that the SYK Hamiltonian in (\ref{SYK}) only makes sense for a positive integer $q$. Here we nevertheless consider a general $q$ for possible generalized theories. For instance, as demonstrated in \cite{Withoff}, the state's fermionic density can be engineered.
Consistent with the general scale invariant theory outlined in \cite{Arguelles}, our result reproduces the entire range of spectral density functions. The environment is ohmic when $q = 2$. It transitions to subohmic for $2 < q < 4$, and deep subohmic for $q > 4$. Furthermore, it is supraohmic for $1 < q < 2$ and ultra-supraohmic for $q < 1$. Later, we will observe that the physical observable, especially the decoherence functional, behaves well across all instances where $q > 1$, though it may become singular at $q = 1$. Consequently, we will restrict the value of $q$ to $q > 1$.
Note that applying (\ref{GH}) directly obtains
 \be
 G_H(t,t')=\frac{g^2Nb^2}{2}\frac{\cos(2\Delta\pi)}{|t-t'|^{4\Delta}}\, ,
 \ee
whose Fourier transform also gives (\ref{GH0}). This  justifies the fluctuation-dissipation relation.

\subsubsection{Various corrections to the low energy Green's functions}
To grasp the corrections to the semiclassical approach of the gravity theory dual to the SYK model, it will be necessary to depart from the large $N$ and low energy limit examined in the previous section. We will first consider the correction to the low energy approximation and then the large-$q$ correction. To study the correction to the low-energy fix point, we make an ansatz that, in the frequency space, the  solution can be expanded as
\bea
\label{ansatz}
&&G_c(\omega)=G^0_c(\omega)(1+A\frac{|\omega|^{2\Delta}}{J^{2\Delta}}+...)\, ,\\
&&\Sigma_c(\omega)=\Sigma^0_c(\omega)(1+B\frac{|\omega|^{2\Delta}}{J^{2\Delta}}+...)\, ,
\eea
where $A$ and $B$ are constants and the $...$ are the higher order terms in $\frac{\omega}{J}$. Recall that from (\ref{Gc}),
\be \label{Gc0}
G^0_c(\omega)\equiv\int dt G^0_c(t,0)e^{i\omega t}=\frac{2 b \pi}{\Gamma(2\Delta)}|\omega|^{2\Delta-1}\Theta(\omega)\, .
\ee
Note that $G^0_c(\omega)$ and $\Sigma^0_c(\omega)$ satisfy (\ref{eom1}) in a small $\omega$ limit, that is $G^0_c(\omega)\Sigma^0_c(\omega)=1$.
In the frequency space, the first equation in (\ref{eom}) becomes
\be
\label{eom1}
G_c(\omega)(\omega-\Sigma_c(\omega))=-1
\ee
Plugging in the ansatz (\ref{ansatz}) into (\ref{eom1}), we have, up to the leading order,
 \be
 \label{pert1}
 \omega G^0_c(\omega)+A\frac{|\omega|^{2\Delta}}{J^{2\Delta}}+B\frac{|\omega|^{2\Delta}}{J^{2\Delta}}=0\, .
 \ee
 Using $G^0_c(\omega)$ in (\ref{Gc0}), Eq. (\ref{pert1}) becomes \footnote{Due to the branch point at $\omega=0$ when $2\Delta$ is fractional, the equation of motion (\ref{eom1}) can be imposed at any branch independently. In the current case, the equation of motion can be applied for just the $\omega>0$ branch.},
\be
A+B=\frac{2 b' \pi}{\Gamma(2\Delta)}\mbox{sgn}(\omega)\Theta(\omega)
\ee
where $b'=J^{2\Delta}b$ is a dimensionless parameter. The second equation in (\ref{eom}) in its Fourier space gives another equation to determine $A$ and $B$, which is, up to the leading order,
\be
-(q-1)A\frac{\Gamma{4\Delta}}{\Gamma(2\Delta)}=B\frac{1}{\pi}\Gamma(2\Delta-1)\sin(2\Delta\pi)\, .
\ee
We can then solve for $A$,
 \be
 A=\frac{2\pi b'}{\Gamma(2\Delta)+\frac{\pi\csc(2\Delta\pi)\Gamma(4\Delta)}{2\Delta\Gamma(2\Delta-2)}}\Theta(\omega)\equiv A(\Delta)\Theta(\omega)\, .
 \ee
This gives the order $(Jt)^{-2\Delta}$ correction to $G_c(t,t')$ in (\ref{ansatz}) as,
\be
\label{smallw}
G_c(t,t')=\frac{be^{-i\pi\Delta}}{(t-t')^{2\Delta}}+\frac{bD(\Delta)e^{-2i\pi\Delta}}{J^{2\Delta}(t-t')^{4\Delta}}+...\, ,
\ee
where
\be
D(\Delta)\equiv A(\Delta)\frac{\Gamma(4\Delta)}{\Gamma(2\Delta)}\, .
\ee
Thus we have the order of $\left(\frac{\omega}{J}\right)^{2\Delta}$ correction to $G_R(\omega)$ given by
 \bea
 &&G_R(\omega)=g^2Nb^2\sin(2\Delta\pi)\Gamma(1-4\Delta)|\omega|^{4\Delta-1}\left(i\cos(2\Delta \pi)\mbox{sign}(\omega)+\sin(2\Delta\pi)\right)\nonumber\\
 &&\quad\quad +\frac{g^2Nb^2 D(\Delta)}{J^{2\Delta}}\sin(3\Delta\pi)\Gamma(1-6\Delta)|\omega|^{6\Delta-1}\left(i\cos(3\Delta \pi)\mbox{sign}(\omega)+\sin(3\Delta\pi)\right)\,+...
 \eea
Then the correction to $G_H(\omega)$ obtained from the zero temperature fluctuation-dissipation theorem  is as follows:
\be
\label{GH1}
G_H(\omega)=\frac{g^2Nb^2\pi}{2}\left(\frac{1}{\Gamma(4\Delta)}|\omega|^{4\Delta-1}+\frac{2D(\Delta)}{J^{2\Delta}\Gamma(6\Delta)}|\omega|^{6\Delta-1}+...\right)\, .
\ee

\subsubsection{Large $q$ correction}
The large $q$ approximation to the Green's functions has been calculated, for example in \cite{Juan_16}. This was done by fixing the parameter $\tilde{J}\equiv (2b)^{-1/2\Delta}$, and taking $q$ to be large. They found that, to the leading order in $1/q$,
 \be
 \label{largeq}
 G_c(t,t')=G^0_c(t,t')\left(1-\frac{2}{q}\frac1{i\tilde{J}(t-t')}+...\right)\, .
 \ee
 Thus we have the correction to $G_R(\omega)$ as
 \bea
 \label{GHq}
 G_R(\omega)&&=\frac{g^2N\pi}{4}\left(\frac{1}{2\tilde{J}^{4\Delta}\Gamma(4\Delta)}|\omega|^{4\Delta-1}(\tan(2\pi\Delta)+i \mbox{sgn}(\omega))\right.\nonumber\\
&&\left.\quad\quad  +\frac{1}{ q\tilde{J}^{4\Delta+1}\Gamma(1+4\Delta)}|\omega|^{4\Delta} \omega(\tan(2\pi\Delta)\mbox{sgn}(\omega)+i )+...\right)\, .
 \eea
The Hadamard function $G_H(\omega)$ becomes
 \be
 \label{GHq}
 G_H(\omega)=\frac{g^2N\pi}{4}\left(\frac{1}{2\tilde{J}^{4\Delta}\Gamma(4\Delta)}|\omega|^{4\Delta-1}+\frac{1}{q\tilde{J}^{4\Delta+1}\Gamma(1+4\Delta)}|\omega|^{4\Delta}\mbox{sgn}(\omega)+...\right)\, .
 \ee

 \subsection{Finite temperature case}
   The finite temperature Green's function is given in (\ref{GT}).  Applying the continuation, $t_E=i t$,  the finite temperature retarded Green's function  in (\ref{GR}) is obtained as
   \be
   G_R^{\beta}(t,t')=ig^2N\left(G_c^{\beta}(it,it')^2-G_c^{\beta}(it',it)^2\right)\Theta(t-t')=2g^2Nb^2\sin (2\pi\Delta)\left(\frac{\pi}{\beta\sinh\frac{\pi t}{\beta}}\right)^{4\Delta}\Theta(t-t')\, .
   \ee
 In the frequency space, we have 
  \bea
  G_R^{\beta}(\omega)&&=-2\pi g^2Nb^2\sin(2\pi\Delta)\left(\frac{2\pi}{\beta}\right)^{4\Delta-1}\frac{\csc(\frac{i\beta\omega}{2}-2\pi\Delta)\Gamma(1-4\Delta)}{\Gamma(1-2\Delta-\frac{i\beta\omega}{2\pi})\Gamma(1-2\Delta+\frac{i\beta\omega}{2\pi})}\, \nonumber\\
  &&=2{\pi} g^2Nb^2\left(\frac{2\pi}{\beta}\right)^{4\Delta-1} \frac{\Gamma(1-4\Delta)}{\Gamma(1-2\Delta)^2} \left(1+i\frac{\beta\omega}{2} \cot(2\pi\Delta)+...\right)\eea
 Using the fluctuation-dissipation relation at finite temperature, and the small frequency expansion, the finite temperature Hadarmard function is expressed as
 \be
 \label{GHb}
 G_H^{\beta}(\omega)=\coth\left(\frac{\beta \omega}{2}\right)\mbox{Im}G_R^{\beta}(\omega)\simeq 2{\pi} g^2Nb^2\left(\frac{2\pi}{\beta}\right)^{4\Delta-1}  \frac{\Gamma(1-4\Delta)}{\Gamma(1-2\Delta)^2}\cot(2\pi\Delta) \, + ...\, .
 \ee
When $q > 4$, increasing the temperature actually lowers the Hadamard function's value. This notable thermal effect was also examined in \cite{Arguelles} for general scale-invariant environments. The subsequent study will demonstrate that the thermal effect could potentially weaken the system's decoherence.

\section{Dissipation and Decoherence}
\label{decoherence}
 To understand the decoherence effect from the SYK environment, we use the same setup of the decoherence experiment as considered in \cite{Lee_25}. The particle probe is prepared in the superposition state, following two classical paths, $\pm \zeta(t)\equiv\pm{ \ell}_0\,e^{-\frac{t^2}{t_0^2}}$. These paths are dictated by the external potential and the particle is effectively separated by a distance of ${ \ell}_0$ and for a duration of $t_0$. The particle is then recombined for an interference experiment. In the probe approximation and by assuming a linear coupling between the probe and the environment, the decoherence strength is characterized by the decoherence functional as (see the derivations in \cite{Lee_25}),
\be \label{W}
   \mathcal{W}=-  \int\frac{d\omega}{2\pi}\; G_H(\omega) \bigg\vert \int
   dt \, \zeta(t) \, e^{-i\omega t} \bigg\vert^2 \, ,
   \ee
where $G_H(\omega)$ is the Hadamard function of the environment field. In the following, we will calculate the decoherence functionals from various approximate solutions provided by the Hadamard functions of the SYK environments.

\subsection{zero temperature case}
The leading low energy contribution to the $G_H(\omega)$ at zero temperature is given in (\ref{GH0}) where  the decoherence functinal in (\ref{W}) is obtained as
\be
 \mathcal{W}_0=-{ \ell}_0^2g^2N b^2\frac{\pi \Gamma(2\Delta)2^{2\Delta-2}}{\Gamma(4\Delta)}t_0^{2-4\Delta}\, .
 \ee
Note that the value of $\mathcal{W}_0$ is negative for all $q=\frac1{\Delta}>1$. And  the decay rate, $\frac{d\mathcal{W}}{dt_0}\propto t_0^{1-4\Delta}$ approaches a constant as $q$ approaches $4$. Comparing with the result in \cite{Lee_25}, it is interesting to see that  a constant decay rate is possible  even in the zero-temperature environment, which has the subohmic spectrum. This can be attributed to the fact that the SKY environment consists of degrees of freedom with all-to-all coupling, which can scramble information very quickly.  In the deep subohmic case when $q>4$, the decay rate can even increase with $t_0$. The proportional constant in the decay rate also depends on $q$. We found that as $q$ increases from $q=2$, the proportional constant increases initially and starts to decrease as $q$ is large enough. The precise value of $q$ for the proportional constant starts to decrease depending on the value of $J$. For example, when $J=1$, the turning point is near $q\simeq 70$ (see Fig. \ref{fig1}),  and this turning point $q$ will increase as $J$ increases. It should also be noted that, as $q$ increases ($\Delta$ decreases), the higher-order terms in the low-energy expansion in (\ref{ansatz})  become more significant, and the leading-order behavior of the Green's functions can no longer be trusted. Thus, in the regions where the above result is trusted (i.e. when $q$ is small enough), it agrees with our intuition that, as the number of fermions in the interaction increases, the fluctuations will scramble the probe system more efficiently, resulting in a larger decoherence effect.  It is also worth noting that when $q\lesssim2$ in the supraohmic environment, the decay rate becomes slower as $q$ decreases, consistent with \cite{Lee_25}.  As $q$ approaches $1$, the proportional constant in the decay rate can be singular, and we suspect the theory is not well-defined above that point.

\begin{figure}
\centering
    \scalebox{0.5}{\includegraphics{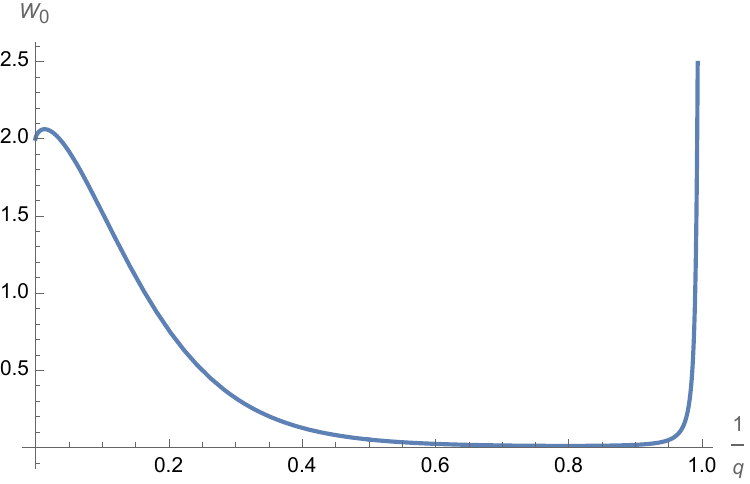}}
\caption{The proportional constant in the leading zero temperature contribution to the decoherence functional, as function of $q$ and is in arbitrary unit.}\label{fig1}
\end{figure}

\subsubsection{The first-order low energy correction}
\begin{figure}
\centering
    \scalebox{0.5}{\includegraphics{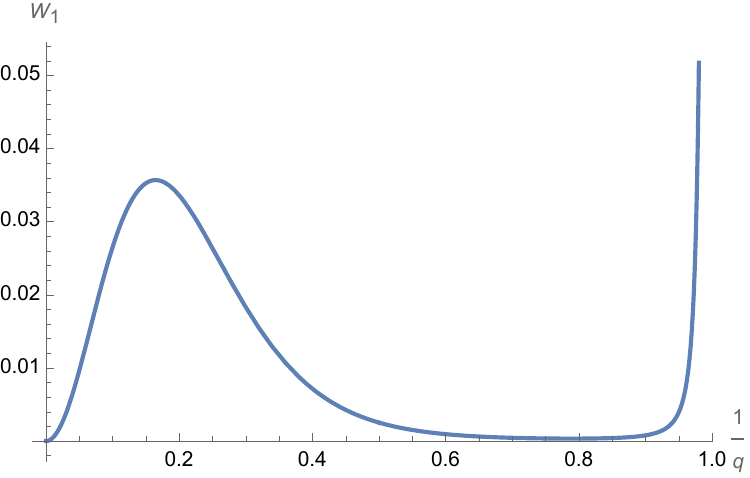}}
\caption{The proportional constant in the sub-leading zero temperature contribution to the decoherence functional, as function of $q$ and is in arbitrary unit.}\label{fig2}
\end{figure}

The order-$(\omega/J)^{2\Delta}$ contribution to $G_H(\omega)$ in (\ref{GH1}) gives the correction to the decoherence coefficient with
\be
\mathcal{W}_1=-{ \ell}_0^2g^2Nb^2\frac{\pi D(\Delta)\Gamma(3\Delta)2^{3\Delta-1}}{J^{2\Delta}\Gamma(6\Delta)}t_0^{2-6\Delta}\, .
\ee
Note the correction is negative. The proportional constant initially increases as $q$ increases from 2, and then eventually decreases as $q$ becomes larger than about 6 (this value depends on $J$, and here we have chosen $J = 1$). This behavior is illustrated in
Fig.\ref{fig2}.

\subsubsection{Large-$q$ expansion}
\begin{figure}
\centering
    \scalebox{0.5}{\includegraphics{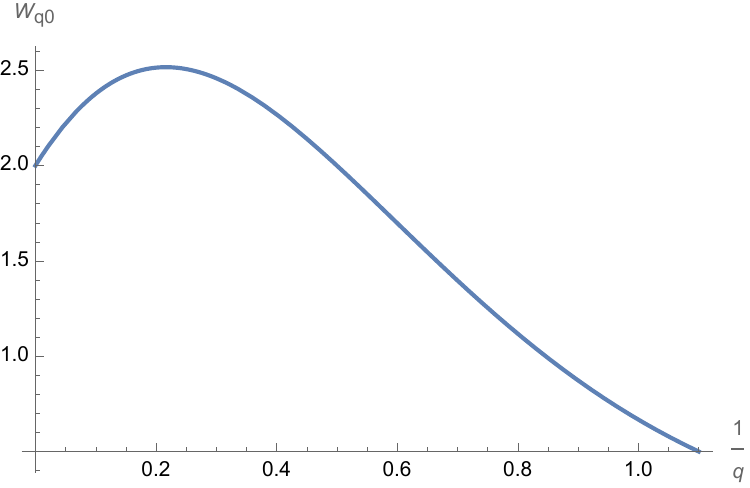}}
\caption{The proportional constant in the leading large $q$ contribution to the decoherence functional, as function of $q$ and is in arbitrary unit.}\label{fig3}
\end{figure}

Even though the leading contribution to the Green's function in the large $q$ expansion (see (\ref{largeq})) is the same as in the low-energy expansion (see (\ref{smallw})), the scaling in $q$ is different. This is because, in the first case, the coupling $J$ is fixed, whereas in the second case, it is the coupling $J$ that is fixed in taking the low-energy limit. Thus the leading contribution to the decoherence functional takes the form,
  \be
\mathcal{W}_{q0}=-{ \ell}_0^2g^2N b^2\frac{\pi \Gamma(2\Delta)2^{2\Delta-4}}{\tilde{J}^{4\Delta}\Gamma(4\Delta)}t_0^{2-4\Delta}\, .
\ee
And we illustrate the $q$-scaling of the proportional constant in Fig. \ref{fig3}.

The sub-leading large $q$ contribution to the Hadamard function is given in (\ref{GHq}). Since this correction term to the Hadamard function is an odd function in $\omega$, it gives zero contribution to the decoherence functional as can be seen from equation (\ref{W}). This is due to our choice of the symmetric superposition paths in the interference (thought) experiment. We expect that for general superposition paths, the decoherence functional from this correction can be non-zero, and will scale in time as $t_0^{1-4\Delta}$.

\subsection{finite temperature case}
\begin{figure}
\centering
    \scalebox{0.5}{\includegraphics{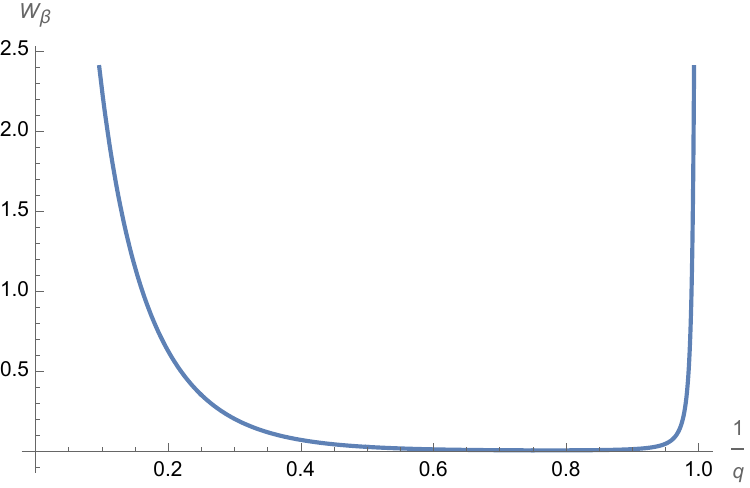}}
\caption{The proportional constant in the finite temperature contribution to the decoherence functional , as function of $q$ and is in arbitrary unit.}\label{fig4}
\end{figure}

For the finite temperature case, the leading small $\omega$ contribution to $G^{\beta}_H(\omega)$ is given in (\ref{GHb}) and this gives the leading late time contribution to the decoherence functional as
  \be
  \mathcal{W}_{\beta}=-{ \ell}_0^2 g^2Nb^2\left(\frac{2\pi}{\beta}\right)^{4\Delta-1} \frac{\pi \Gamma(\frac12-2\Delta) 2^{\frac{1}{2}-4 \Delta}}{\Gamma(1-2\Delta)}\cot(2\pi\Delta)t_0\, .
  \ee
This contribution is always negative and it gives the constant decay rate as found in \cite{DSW_22,DSW_23,Lee_25} for the decoherence from thermal or black hole environments. Interestingly the result of the constant decay rate is independent of $q$. However the proportional constant does depend on $q$ and it increases monotonically as $q$ increases from $q>1$. 
The value of $\mathcal{W}_{\beta}$ diverges as $q$ approaches infinity (see Fig \ref{fig4}). However, as we noted earlier, we cannot place too much trust in the low-energy results as $q$ is large. It is also interesting to notice that the proportional constant is temperature-dependent and scales as $T^{\frac4{q}-1}$. We see that in the  deep sub-ohmic region when $q>4$, the decoherence effect actually decreases as the temperature raises. This counterintuitive result may be due to the fact that, in a deep sub-ohmic environment, infrared modes dominate the fluctuations, and increasing the temperature actually suppresses these modes.

\section{Conclusion}
In this work, we establish the influence functional formalism for SYK models. We demonstrate the fluctuation-dissipation relation in the generalized SYK model incorporating the q-fermion interaction term.  We also found that, depending on the value of q, the spectrum of the noise can exhibit ohmic, supraohmic, or sub-ohmic behavior. Specifically, we observed deep sub-ohmic behavior when $q>4$, where infrared modes dominate noise fluctuations. Here, we provide a specific microscopic SYK environment for $q=6,8,...$. 

We study the decoherence effects of SYK environments on a particle probe using this formalism. In a thought experiment involving interference between two superimposed classical paths of the probe particle, the decoherence effect can be characterized by the decoherence functional. We calculated decoherence functionals from zero- and finite-temperature environments consisting of low-energy fixed-point theories of generalized SYK models. Our results are consistent with the intuition that, as $q$ increases, SYK environments decohere the quantum state of the particle probe more efficiently. Additionally, we calculated sub-leading contributions from low-energy and large $q$ corrections to the decoherence functional. All of the decoherence coefficients that we calculated are negative and consistent with unitarity. Our formulas for various Green's functions are valid in the infrared (IR) limit, and the decoherence coefficients are smooth functions of $q$ when $q>1$. Note that when $q=2$, the two-point correlator of the SYK fields can be solved exactly, without the low-energy approximation \cite{Juan_16}. Studying this case in detail in the future will be interesting.

In the large $N$ limit, the low energy fixed points of SYK models have a holographic interpretation as semi-classical gravity theories with black hole solutions. Our finite-temperature results, similar to those in \cite{Lee_25}, can be interpreted as a decoherence effect from black holes. We found consistency between two methods, both of which predict a constant decoherence rate. However, in the zero-temperature case, SYK models predict sub-ohmic noise. This is difficult to produce in perturbative quantum field theory and Lifshitz holography (see, for example, \cite{Lee_25}), where only ohmic and super-ohmic noise are found. It would also be interesting to interpret our results on large-$q$ and low energy corrections to the fixed-point theory in the context of the gravity dual. Another interesting area for future research is the finite-$N$ correction to SYK Green's functions, which we do not calculate here. This may reveal what quantum gravity effects may look like in the dual gravity theory.

\acknowledgments

The work of C.P.Y. was supported in part by the National Science and Technology Council, R.O.C. (NSTC 115-2112-M-259-009). The work of D.S. L. was supported in part by the National Science and Technology
Council, R.O.C. (NSTC 114-2112-M-259-007-MY3). D.S.L. thanks Prof. Andreas Schafer at the University of Regensburg for the hospitality extended during a visit where part of this work was carried out. C.P. Y. would also like to thank Chong-Sun Chu, Pei-Ming Ho, Feng-Li Lin, and Chen-Te Ma  for useful comments on this work during the Taiwan String Workshop 2026.

\end{document}